\pdfoutput=1

\documentclass[letterpaper,twocolumn,10pt]{article}
\usepackage{usenix2019_v3}

\usepackage{amsmath,amssymb,amsfonts}
\usepackage{graphicx}
\usepackage{booktabs}
\usepackage{textcomp}

\begin{document}

\date{}

\title{\Large \bf UnifiedSparse: Cross-Phase KV Pooling for Disaggregated Sparse LLM Serving}

\author{
{\rm Jiazhi Mi$^{1}$, Zicong Hong$^{2}$, Jian Lin$^{1}$, Ye Yang$^{3}$, Jiawei You$^{1}$, Haodong Wang$^{1}$,}\\
{\rm Yi Xiong$^{4}$, Qianli Liu$^{1}$, Yangjia Hu$^{1}$, Bochao Wang$^{5}$, Song Guo$^{1,*}$}\\[0.5em]
$^{1}$The Hong Kong University of Science and Technology\quad
$^{2}$EPFL\quad
$^{3}$Universiti Sains Malaysia\\
$^{4}$University of Science and Technology of China\quad
$^{5}$Tencent\\[0.3em]
} 

\maketitle

{\renewcommand{\thefootnote}{\fnsymbol{footnote}}%
\footnotetext[1]{Corresponding author.}}

\begin{abstract}
 Conventional prefill--decode disaggregation separates phase computation but confines all key--value (KV) caches to decode-side high-bandwidth memory (HBM). Native sparse attention makes this capacity limit the main bottleneck: although it reduces per-step KV reads, the complete KV history must stay resident for future selections, saturating decode HBM well before compute. Existing approaches trade latency for capacity: data-parallel attention avoids tensor-parallel KV replication at the cost of higher compute and communication overheads, while host-memory offloading places slow PCIe transfers on the decode critical path. We observe that prefill and decode have complementary memory demands. Prefill GPUs use little HBM for active prompts and can offload prefix caches to host DRAM, leaving substantial HBM available to store decode KV for low-latency access over intra-node NVLink. Based on this observation, we present UnifiedSparse, a cross-phase KV management system that decouples KV storage from decode parallelism. By co-locating paired prefill and decode GPUs within the same NVLink domain, UnifiedSparse retains hot sparse KV pages on decode GPUs and pools cold pages in prefill HBM while keeping phase computation disaggregated. It introduces per-layer KV block management to decouple block allocation and reclamation across layers, capacity-aware scheduling to coordinate persistent decode KV with bursty prefill demand, and dual-granularity caching with an overlapped NVLink Switch retrieval kernel that hides remote fetches behind local attention. Across three frontier sparse-attention MoE models under long-context agentic workloads, UnifiedSparse improves SLO-constrained goodput by $1.49\times$--$1.77\times$ over pure-HBM vLLM and $1.51\times$--$1.70\times$ over host-offloading HiSparse. Under stricter latency SLOs, UnifiedSparse outperforms HiSparse by up to $5.30\times$.
\end{abstract}

\begin{figure}[!t]
    \centering
    \includegraphics[width=0.95\columnwidth]
    {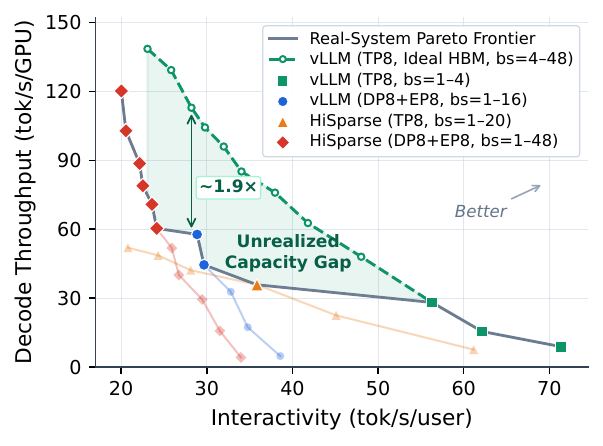}
    \caption{Decode throughput per GPU versus interactivity
($1000/\mathrm{ITL}$) for GLM-5.1-FP8 with 128K cold prompts
on 8$\times$H20-3e GPUs.
DP and HiSparse trade latency for throughput, while
idealized TP8 with unbounded HBM reveals unrealized
throughput potential.}
    \label{fig:motivation}
    \vspace{-0.1cm}
\end{figure}

\section{Introduction}

Prefill--decode (PD) disaggregation is widely adopted for long-context LLM serving~\cite{distserve2024,splitwise2024}. Running the two phases on separate GPUs keeps long prefills from stalling decode and lets each phase tune its own resources and parallelism. After prefill GPUs process a prompt, they transfer the resulting key--value (KV) cache to decode GPUs, which retain it in high-bandwidth memory (HBM) and append new entries throughout decoding. Thus, although PD disaggregation decouples prefill and decode computation, the KV capacity available for decoding remains bounded by the HBM of decode GPUs.

This capacity limit becomes the primary bottleneck for long-context models with native sparse attention~\cite{nsa2025,deepseekv32_2025}. At each layer, sparse attention dynamically selects and reads only a small fraction of the KV cache, shifting decode latency from unamortizable per-request KV reads to MoE layers where batching amortizes weight fetches and boosts throughput. Yet because this selection varies across layers and steps, the entire KV cache must remain resident. Sparse attention thus reduces KV \emph{access} without reducing KV \emph{retention}, causing decode HBM to saturate well before compute.

Existing systems address this limit through two approaches: changing decode parallelism and host-memory offloading. First, systems such as DeepInfer~\cite{deepinfer2026} replace tensor parallelism (TP) with data-parallel (DP) attention to avoid replicating the shared latent KV cache~\cite{deepseekv2_2024,deepseekv32_2025} of frontier sparse-attention models; however, DP increases decode latency and remains bounded by decode HBM. Second, HiSparse~\cite{hisparse2026} and OasisKV~\cite{oasiskv2026} offload the KV cache to host DRAM, but recurring misses expose slow PCIe transfers on the decode critical path. Figure~\ref{fig:motivation} shows this trade-off for GLM-5.1 at 128K context on an 8-GPU NVIDIA H20-3e node. Both approaches (solid) fall well short of TP8 with ideal HBM (dashed), which achieves up to $1.9\times$ higher throughput. Closing this gap requires separating where KV caches are stored from where decoding runs, without losing TP's low latency.

To achieve this separation, our key insight is that prefill GPUs can serve as an additional HBM tier for decoding. Three properties enable this design. (1) Prefill HBM is largely underutilized. On GLM-5.1, active prefill execution occupies under 9\% of prefill KV capacity, while 57--74\% is free, holds unreferenced prefix caches, or is stalled awaiting decode admission. Unreferenced prefix caches can be offloaded to host DRAM, as their one-time loading latency fits within prefill computation~\cite{cachedattention2024,strata2026}. (2) Sparse attention exhibits strong access locality. The hottest 40\% of KV pages account for 85\% of accesses, allowing decode GPUs to retain only a compact hot working set locally and leave cold pages on prefill GPUs. (3) Intra-node NVLink supports low-latency remote retrieval. With over $7\times$ the bandwidth of PCIe, NVLink allows remote fetches from prefill HBM to overlap with local attention execution.

\begin{figure}[!t]
    \centering
    \includegraphics[width=\columnwidth]{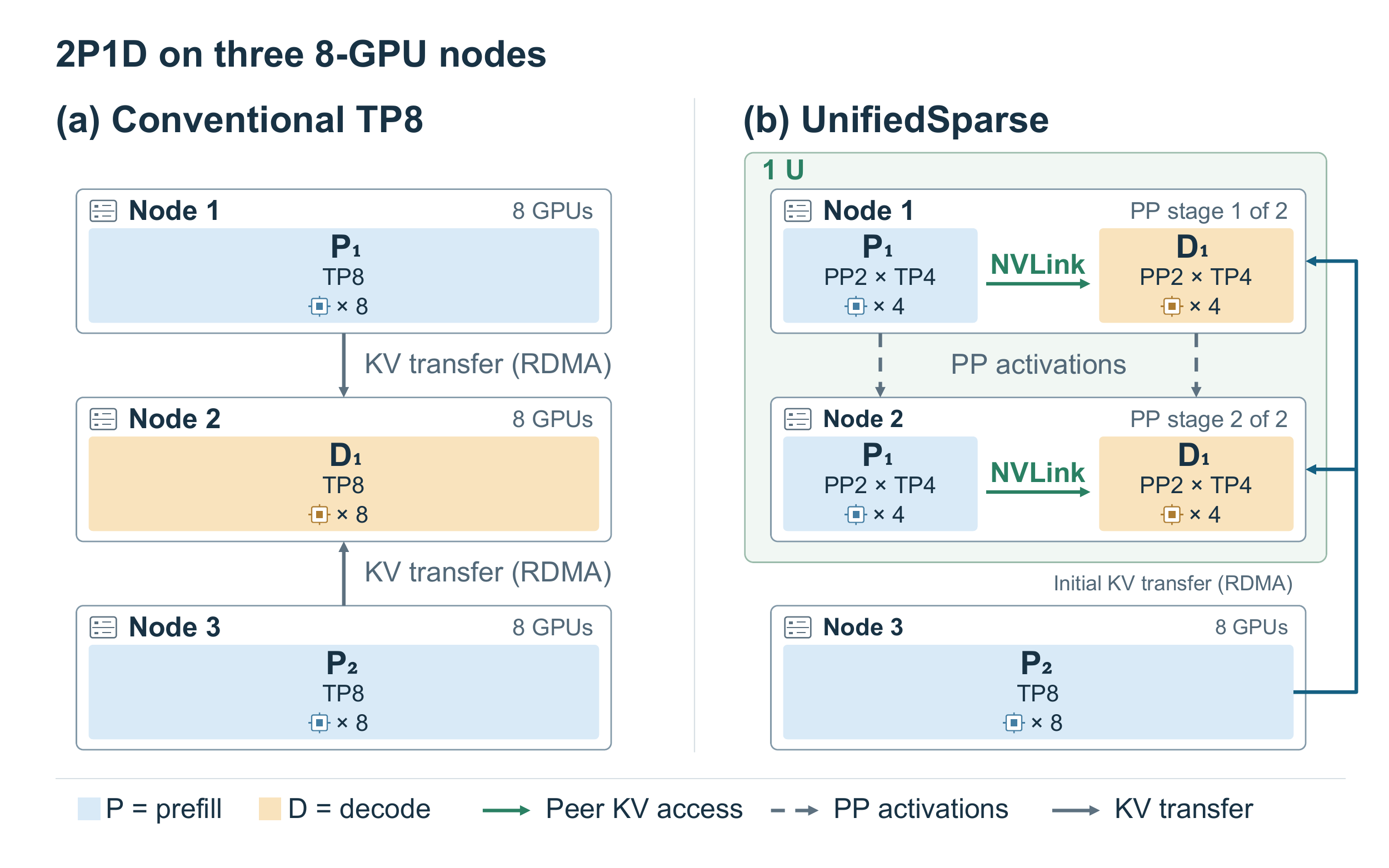}
    \caption{Illustrative 2P1D deployment on three 8-GPU nodes
using TP8 as an example.
Unlike conventional node-isolated TP8 (a), UnifiedSparse 
requires paired prefill and decode GPUs to share an NVLink
domain; on 8-GPU nodes, pipeline parallelism (b) is one
realization that co-locates matching stages within the same
NVLink domain to enable remote KV access while preserving
disaggregated computation.}
    \label{fig:placement_2p1d}
\end{figure}

In this paper, we present UnifiedSparse, a cross-phase KV management
system for PD-disaggregated serving that pools HBM across prefill
and decode GPUs. Specifically, UnifiedSparse migrates hot pages of
each sparse layer to decode GPUs, retains cold pages in prefill
HBM, and fetches missing KV entries over NVLink. The core placement requirement is simply that paired prefill
and decode GPUs share an NVLink domain. On clusters with large
multi-node NVLink domains or smaller model-parallel degrees,
this co-location holds directly; when an instance would
otherwise occupy an entire node (e.g., conventional TP8 on
8-GPU nodes), pipeline parallelism (such as PP2$\times$TP4)
provides one practical way to co-locate matching prefill and
decode stages within the same NVLink domain
(Figure~\ref{fig:placement_2p1d}). However, sharing prefill HBM
raises three key challenges.

\textbf{Granularity mismatch.} Hot-page migration operates independently at each layer, whereas existing KV allocators reclaim physical blocks across all layers as a whole. Because a physical block stays pinned whenever any layer retains a cold page, migrating 40\% of pages per layer frees only 7.6\% of physical blocks. UnifiedSparse introduces per-layer KV block management, replacing the shared cross-layer block table with per-layer page tables so each layer allocates and reclaims physical blocks independently.

\textbf{Shared prefill-HBM contention.} Persistent decode cold pages share HBM with bursty local prefill demand on paired prefill GPUs, decoupling HBM occupancy from prefill compute load. Consequently, scheduling requests solely by compute load can route transient prefill bursts onto heavily occupied prefill GPUs, oversubscribing physical memory and causing admission stalls. UnifiedSparse resolves this contention with a capacity-aware scheduler that tracks live effective headroom to co-balance compute and KV in symmetric deployments, and exploits request compute--memory asymmetry in asymmetric deployments to skew transient prefill KV onto standalone instances while preserving compute balance.

\textbf{Transfer amplification vs.\ fine-grained fetch inefficiency.} Remote KV fetches lie on the decode critical path and face a tension between transfer amplification and metadata overhead: block-level LRU wastes interconnect bandwidth by moving entire blocks when only a few tokens are needed, whereas token-level KV management inflates page-table metadata by orders of magnitude. Moreover, under TP decoding, naive per-rank unicast reads bottleneck at a single prefill GPU's NVLink bandwidth while scattered token-level fetches underutilize the interconnect. UnifiedSparse addresses both issues with dual-granularity caching (combining heat-gated block promotion with token-granular fetching into a bounded token buffer) and an overlapped decode-side pull kernel that uses NVLink Switch multicast, multi-token coalescing, and multi-buffer pipelining to hide remote fetches behind local attention without stealing prefill SMs.

In summary, this paper makes three contributions:
\begin{itemize}
    \item \textbf{Characterization of disaggregated sparse LLM serving.} We show that native sparse attention decouples KV access from retention while leaving prefill HBM largely underutilized, exposing a cross-phase HBM pooling opportunity over intra-node NVLink.
    \item \textbf{Cross-phase KV pooling system.} We design UnifiedSparse, which co-locates paired prefill and decode GPUs within the same NVLink domain and integrates per-layer KV block management, capacity-aware scheduling, and dual-granularity caching with overlapped NVLink retrieval.
    \item \textbf{Implementation and evaluation.} We implement UnifiedSparse on vLLM and evaluate it on a 32-GPU NVIDIA H20-3e cluster across DeepSeek-V3.2, GLM-5.1, and Mistral-Large-4. Under long-context agentic workloads, UnifiedSparse achieves $1.49\times$--$1.77\times$ higher goodput under latency service-level objectives (SLOs) than HBM-only vLLM and $1.51\times$--$1.70\times$ over host-offloading HiSparse (up to $5.30\times$ under tighter SLOs).
\end{itemize}

\section{Background}
\label{sec:background}

\subsection{PD-Disaggregated LLM Serving}

LLM inference consists of two phases: prefill and decode.
Prefill processes prompt tokens in parallel to produce
KV states, while decode generates tokens autoregressively
by reusing historical KV and appending
new KV~\cite{orca2022,pagedattention2023}.
PD disaggregation assigns the two phases to separate GPUs,
enabling independent scheduling and resource
allocation~\cite{distserve2024,splitwise2024}.
In conventional deployments, prompt KV is transferred to
decode GPUs and retained in their HBM alongside
decode-generated KV.

Serving systems aim to maximize throughput while satisfying
latency SLOs.
Time-to-first-token (TTFT) measures the latency from request
arrival to the first output token.
Inter-token latency (ITL) measures the interval between
consecutive output tokens, while time-per-output-token
(TPOT) averages these intervals within a
request~\cite{distserve2024}.
To meet these objectives, serving systems employ multiple
parallelism strategies.
TP partitions model parameters and computation across GPUs,
enabling intra-request parallelism.
DP distributes requests across replicas, enabling
request-level parallelism.
Pipeline parallelism (PP) partitions successive layers
across GPU groups.
For mixture-of-experts (MoE) models, expert parallelism
(EP) distributes experts across GPUs and can be combined
with other parallelism strategies.
Together, these strategies determine the distribution of
computation, model parameters, and KV states across GPUs.

\subsection{Sparse Attention and MLA}

Native sparse attention reduces the amount of historical
KV processed by main attention through model-defined
selection mechanisms~\cite{nsa2025}.
DeepSeek Sparse Attention (DSA) has been adopted by
several frontier LLMs, including
DeepSeek-V3.2~\cite{deepseekv32_2025},
GLM-5.1~\cite{zeng2026glm}, and
Mistral-Large-4~\cite{mistralai2026mistrallarge4}.
DSA employs a lightweight indexer to select the top-$k$
historical positions for main attention.
These selections can vary across layers and decoding steps.

Although sparse selection reduces KV accesses, unselected
entries in DSA must remain available for future queries.
The retained KV footprint therefore grows with context
length despite a bounded selection budget.
Multi-Head Latent Attention (MLA), commonly used with DSA,
reduces per-token KV storage through a shared latent
representation~\cite{deepseekv2_2024}.
When independently materialized on each TP rank,
this representation is replicated across ranks,
increasing HBM consumption.

\subsection{Prefix Reuse}

Prefix caching enables requests with matching prompt
prefixes to reuse computed KV, avoiding
redundant prefill computation
~\cite{vllm_prefix_caching,sglang2024}.
We refer to the unmatched prompt suffix as the tail.
While only tail tokens require new KV computation,
reused prefix KV must remain available to attention.
Thus, requests with the same prompt length can have
different computation demands depending on prefix reuse.

Multiple requests may reference the same physical KV
storage~\cite{pagedattention2023,vllm_prefix_caching}.
Storage referenced by active requests cannot be reclaimed
unless these references are released or redirected to
another valid copy.
KV without active references can be retained for future
reuse, evicted, or offloaded to host memory.

\subsection{KV Storage Management}

Serving systems commonly manage KV storage in blocks.
PagedAttention maps logical token blocks to physical
KV blocks, enabling non-contiguous allocation and
reclamation~\cite{pagedattention2023}.
With coupled cross-layer allocation, a shared block table
maps each logical block to a common physical block index
across layers.
The available KV capacity on each GPU is determined
by the HBM remaining after accounting for model weights,
activations, and execution workspaces.

KV can reside in local GPU HBM, host DRAM, or peer
GPU HBM~\cite{flexgen2023,memserve2024}.
Host-memory offloading typically maintains a bounded
GPU-resident working set while storing the remaining
KV in host DRAM.
Although prefetching can hide some transfer latency,
dynamically selected entries may still cause cache misses.
On supported GPU topologies, NVLink enables direct
GPU-to-GPU transfers without host-memory
staging~\cite{nvidia_cuda_multigpu}.
Unlike the initial prompt-KV handoff, remote KV retrieval
during decoding may recur across steps and layers,
and must complete before the fetched entries are
consumed by attention.

\begin{figure}[!t]
    \centering
    \includegraphics[width=\columnwidth]{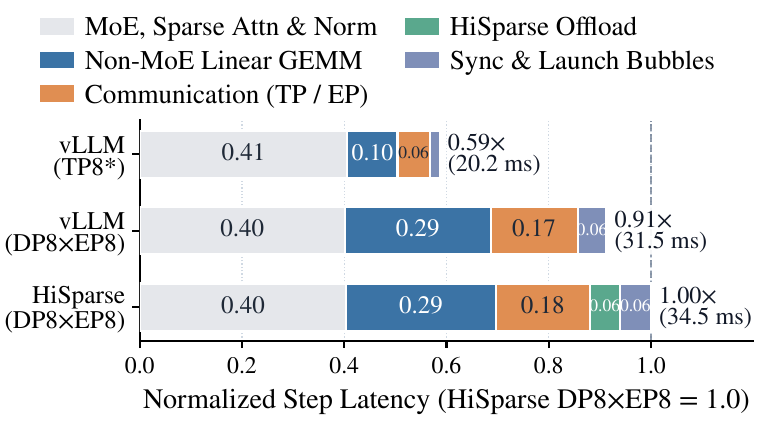}
    \caption{Decode-step latency breakdown of GLM-5.1-FP8
on 8$\times$H20-3e GPUs (128K context, batch size 4).
DP8+EP8 increases computation and communication
overheads, while HiSparse further incurs PCIe retrieval
and cross-rank cache-miss delays.}
    \label{fig:latency_breakdown}
\end{figure}

\section{Bottlenecks and Motivation}
\label{sec:motivation}

We profile GLM-5.1-FP8 on H20-3e GPUs to examine why existing PD-disaggregated
serving systems are bottlenecked on native sparse-attention LLMs. Our study
reveals a capacity--latency dilemma (\S\ref{sec:moti-dilemma}) and three
empirical opportunities for cross-phase HBM pooling (\S\ref{sec:moti-opp}).

\subsection{The Capacity--Latency Dilemma}
\label{sec:moti-dilemma}

In conventional PD disaggregation, retaining all KV states in decode HBM
couples KV capacity to decode parallelism. To overcome TP's HBM capacity
limit without replicating shared latent
KV~\cite{deepseekv2_2024,deepseekv32_2025}, existing systems either adopt
data-parallel attention (vLLM~\cite{vllm_preemption}) or offload KV caches
to host DRAM (HiSparse~\cite{hisparse2026}, OasisKV~\cite{oasiskv2026}). As
Figure~\ref{fig:motivation} shows, both approaches incur higher inter-token
latency (ITL), leaving up to a $1.9\times$ throughput gap relative to TP8
with unbounded HBM.

Figure~\ref{fig:latency_breakdown} explains this gap via a per-step decode
latency breakdown (128K context, $\text{bs}=4$). While core computation
remains nearly invariant, switching from TP8 to DP8+EP8 increases step
latency from 20.2~ms to 31.5~ms due to unsharded dense GEMMs, EP
collectives, and synchronization bubbles. Adding host offloading (HiSparse)
further increases step latency to 34.5~ms due to residency lookups, PCIe
transfers, and cross-rank miss stragglers.

\noindent\textbf{Takeaway.}
\textit{Existing approaches expand decode KV capacity
at the cost of higher decode latency.
To achieve higher throughput without sacrificing TP's
low latency, we need additional GPU-resident KV capacity
beyond decode-side HBM.}

\begin{figure}[t]
    \centering
    \includegraphics[width=0.9\columnwidth]
    {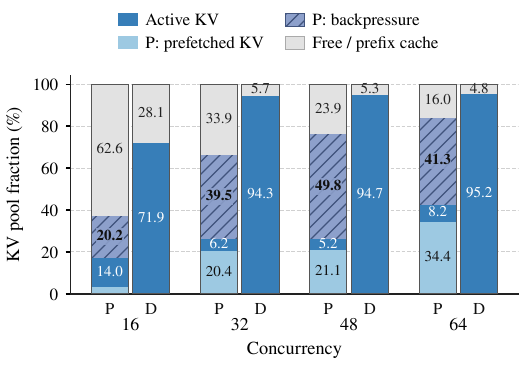}
\caption{KV memory composition of prefill (P) and
decode (D) for GLM-5.1 (DP8+EP8, 149K context).
Decode KV occupancy approaches saturation, while
prefill memory holds substantial inactive or backpressured
KV. Backpressure denotes completed prompt KV awaiting
decode admission.}
    \label{fig:kv-composition}
\end{figure}

\begin{figure}[t]
    \centering
    \includegraphics[width=\columnwidth]
        {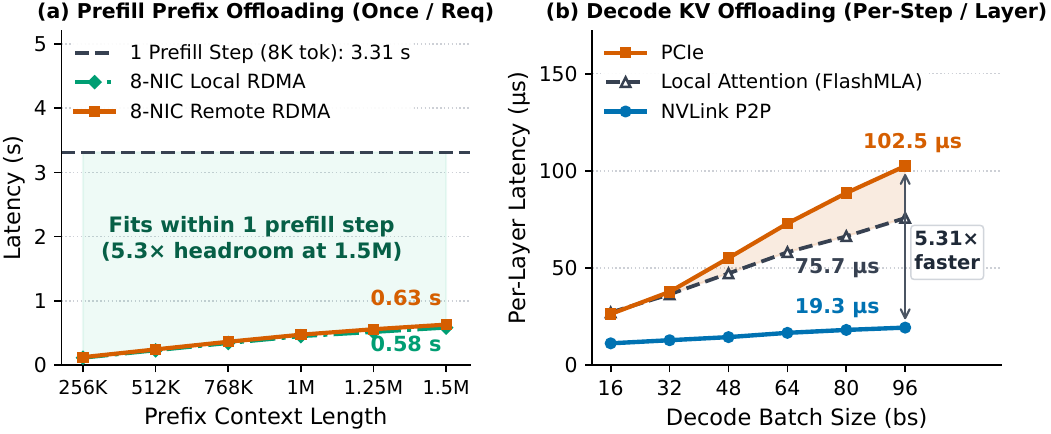}
    \caption{KV transfer latency for GLM-5.1
(8$\times$H20-3e, DP8).
(a) Host-memory prefix loading fits within an 8K-token
prefill step.
(b) NVLink retrieval fits within the local attention
window, whereas PCIe retrieval exceeds it
(MTP $k=1$, top-$k=2048$, 10\% miss rate).}
    \label{fig:interconnect}
\end{figure}

\subsection{Opportunities for HBM Pooling}
\label{sec:moti-opp}

Prefill GPUs offer an additional source of GPU-resident
KV capacity. Three observations make this approach
promising.

\noindent\textbf{Observation 1: Active prefill requests
occupy a small fraction of prefill KV memory.}
On a 32-GPU cluster (2P2D, 16 GPUs per phase) running
GLM-5.1 (DP8+EP8) on the 149K AgentX workload
(Figure~\ref{fig:kv-composition}), active requests fill
94.3--95.2\% of decode KV memory at concurrency 32--64,
whereas running prefill requests occupy 5.2--8.2\% of
prefill KV memory.
Meanwhile, 57.3--73.7\% of prefill KV memory is free,
holds evictable prefix caches, or stores completed
prompts waiting for decode admission
(\emph{backpressure}).
Relieving decode memory pressure can reduce handoff
stalls, allowing backpressured storage to be repurposed
for active decoding.

\noindent\textbf{Observation 2: Prefill tolerates host-memory
offloading, whereas decode benefits from NVLink.}
In prefill (Figure~\ref{fig:interconnect}(a)), prefix
KV is loaded once per request: reading 1.5M prefix
tokens from host DRAM over 8-NIC RDMA takes
0.58--0.63~s, well within a single 8K-token prefill
step (3.31~s).
In decode (Figure~\ref{fig:interconnect}(b)), sparse
KV misses can recur across layers and steps.
At $\text{bs}=96$, PCIe fetches (102.5~$\mu$s) exceed
local FlashMLA attention (75.7~$\mu$s), whereas NVLink
retrieval (19.3~$\mu$s) fits within the attention
computation window.

\noindent\textbf{Observation 3: Sparse KV accesses
exhibit strong locality across pages and tokens.}
Our decode traces show two complementary access patterns.
First, page accesses are highly skewed: the hottest
40\% of pages account for 85\% of all selected-token
accesses.
Second, token selections exhibit temporal locality,
with a Jaccard similarity of 0.65 between adjacent
decoding steps.
These patterns motivate retaining hot pages locally
and buffering frequently selected tokens from cold
pages to reduce remote KV transfers.

\noindent\textbf{Takeaway.}
\textit{Prefill GPUs offer additional KV capacity,
while sparse access locality and NVLink provide
opportunities to reduce remote access overhead.
Together, these observations motivate cross-phase
HBM pooling while keeping prefill and decode
computation disaggregated.}


\begin{figure}[t]
    \centering
    \includegraphics[width=\columnwidth]
    {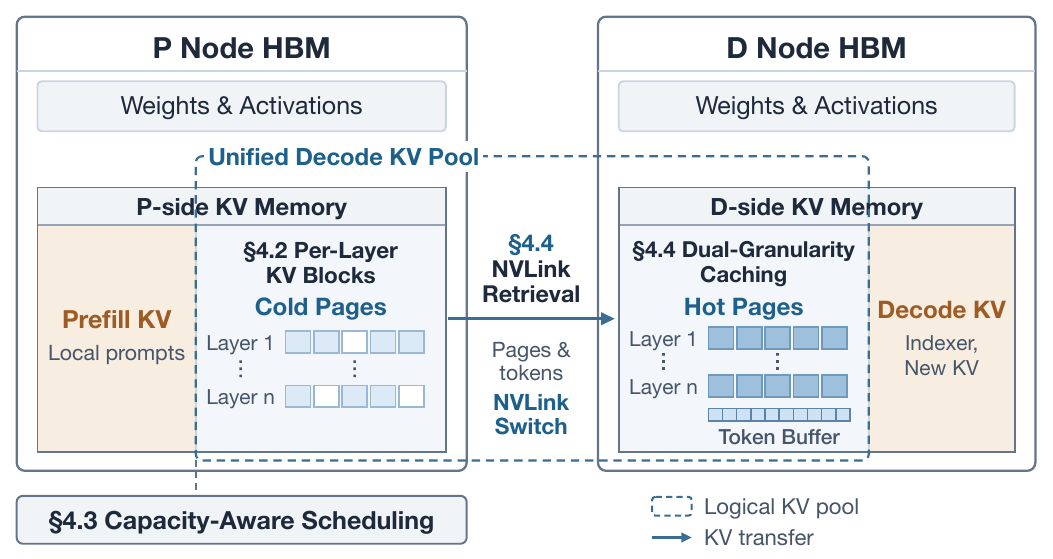}
    \caption{\textbf{UnifiedSparse architecture.}
Prefill GPUs retain cold decode KV alongside local
prefill KV.
Per-layer KV block management decouples allocation across layers,
capacity-aware scheduling mitigates shared-HBM contention,
and dual-granularity caching with NVLink retrieval
serves remote misses.}
    \label{fig:system_overview}

\end{figure}

\section{UnifiedSparse Design}
\label{sec:design}


\subsection{Design Overview}

UnifiedSparse expands decode KV capacity by pooling HBM
across prefill and decode GPUs while keeping their
computation disaggregated.
It pairs a prefill instance ($P$) with a decode instance
($D$) so that corresponding KV-owning GPUs reside within
the same NVLink domain (for example, by co-locating
matching stages via pipeline parallelism on 8-GPU nodes,
or directly within a larger NVLink domain).
As shown in Figure~\ref{fig:system_overview}, $P$ processes
new prompts while retaining cold prompt KV for $D$,
whereas $D$ keeps hot prompt pages, indexer and
sliding-window states, and decode-generated KV in
its local HBM.
With $N_P$ prefill and $N_D$ decode instances, symmetric
deployments ($N_P=N_D$) pair every prefill instance with
a decode instance, whereas asymmetric deployments ($N_P>N_D$)
include standalone prefill instances ($P_{\mathrm{std}}$)
that provide additional prompt-processing capacity without
retaining cold KV for decoding.

Before dispatching a request, UnifiedSparse's capacity-aware
scheduler selects a prefill instance based on live HBM
headroom and request compute--memory intensity
(\S~\ref{sec:capacity-scheduling}).
After prefill, UnifiedSparse identifies hot pages independently
at each sparse layer using prefill access statistics.
Hot pages are migrated to $D$, while cold pages remain
on $P$ if the request was processed there, or are
transferred from $P_{\mathrm{std}}$ to $P$ otherwise.
Per-layer KV block management enables each layer to
independently allocate and reclaim physical blocks on $P$
and $D$ (\S~\ref{sec:per-layer-page-management}).

During decoding, $D$ first looks up the KV entries
selected by the indexer in its local page cache and
token buffer.
For cache misses, a pull kernel on $D$
retrieves KV from $P$ over NVLink while $D$ computes
attention on locally available entries.
Once retrieval completes, $D$ computes attention on
the fetched entries and merges the two partial
attention results
(\S~\ref{sec:cache-retrieval}).


\begin{figure*}[t]
    \centering
    \includegraphics[width=0.9\textwidth]
    {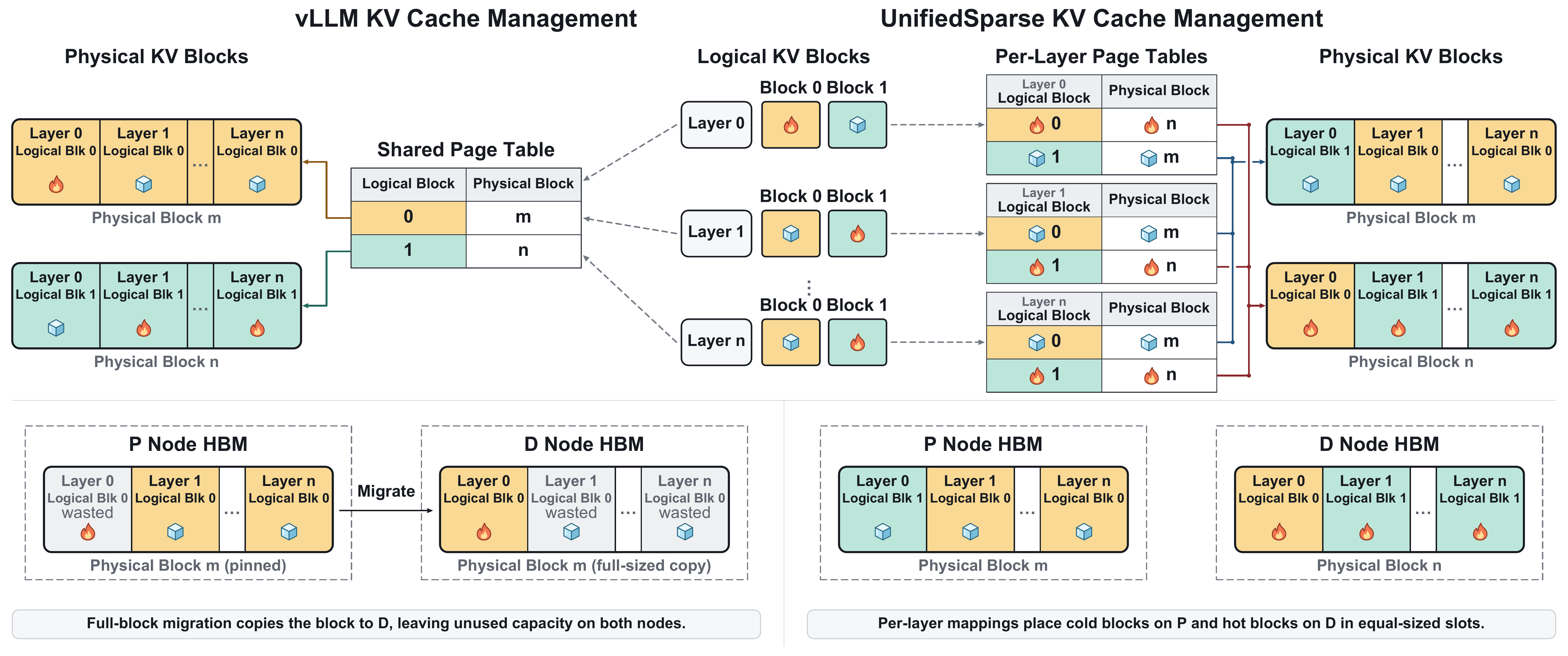}
    \caption{\textbf{Per-layer KV block management.}
Left: Cross-layer allocation pins physical blocks on $P$
and wastes unused layer capacity on $D$ when hot pages
migrate.
Right: UnifiedSparse uses per-layer page tables to map,
pack, and reclaim blocks independently at each layer.}
    \label{fig:kv_layout_migration}
\end{figure*}

\subsection{Per-Layer KV Block Management}
\label{sec:per-layer-page-management}

\textbf{Cross-layer hotness divergence breaks coupled block allocation.}
In native sparse-attention LLMs, each layer performs sparse
selection independently and attends to different parts of
the context, causing the hot KV working set to vary
substantially across layers.
As illustrated in the center of Figure~\ref{fig:kv_layout_migration},
Logical Block~0 is hot at Layer~0 but cold at Layers~1--$n$,
whereas Logical Block~1 exhibits the opposite pattern.
To maximize cache hit rate within a tight decode HBM budget,
UnifiedSparse must therefore identify and migrate hot pages
independently at each layer; migrating the same logical
blocks across all layers would pull cold KV into $D$ and
waste scarce decode capacity.
However, conventional KV allocators such as vLLM's
PagedAttention couple all layers of a logical block under a
single shared page table (Figure~\ref{fig:kv_layout_migration},
left): Logical Block~0 maps uniformly to Physical Block~$m$
across all layers, bundling Layer~0's hot page together with
Layers~1--$n$'s cold pages.
When migrating Layer~0's hot KV to $D$, this coupling wastes
HBM on \emph{both} nodes: on $P$, Physical Block~$m$ remains
pinned by the live cold pages at Layers~1--$n$, leaving
Layer~0's vacated space unusable; on $D$, allocating a
full-sized physical block for Layer~0 leaves the space for
Layers~1--$n$ empty and wasted.
Across dozens of sparse layers, very few logical blocks are
simultaneously hot at every layer, making coupled allocation
incompatible with cross-phase KV pooling.

\textbf{Per-layer page tables enable independent packing and in-place swaps.}
UnifiedSparse resolves this mismatch by replacing the single
shared page table with per-layer page tables
(Figure~\ref{fig:kv_layout_migration}, right), allowing each
layer to allocate, reclaim, and map physical blocks
independently.
In the example of Figure~\ref{fig:kv_layout_migration} (right),
Layer~0 maps its hot Logical Block~0 to Physical Block~$n$
and its cold Logical Block~1 to Physical Block~$m$, while
Layers~1--$n$ map their cold Logical Block~0 to Physical
Block~$m$ and their hot Logical Block~1 to Physical
Block~$n$.
Consequently, cold pages across all layers are grouped into
Physical Block~$m$ while hot pages are grouped into Physical
Block~$n$.
Upon migration, Physical Block~$n$ moves cleanly to $D$
while Physical Block~$m$ remains on $P$, and the source
blocks vacated on $P$ are immediately reclaimed at each layer
for subsequent prefills without waiting for other layers to
release their cold pages, eliminating unused capacity on
both nodes.
During decoding, when $D$ promotes a cold page from $P$ and
evicts a resident hot page, UnifiedSparse performs an in-place
swap by writing the evicted page into the promoted page's
vacated location on $P$ and swapping their per-layer
page-table entries without allocating new blocks.

\textbf{Asynchronous updates and incremental PCIe sync hide metadata overhead.}
Replacing a single cross-layer block table with per-layer
page tables multiplies per-request metadata by the number of
layers, risking control-plane stalls within tight decode
steps.
UnifiedSparse avoids these stalls with two optimizations.
First, because per-layer page swaps reuse blocks already
allocated to a request without changing its block count,
replacement decisions and page-table updates run
asynchronously on the decode worker, overlapping with
ongoing GPU computation rather than serializing between
steps.
Second, UnifiedSparse maintains a persistent copy of the
per-layer page tables in GPU HBM and incrementally transfers
only newly changed entries from DRAM over PCIe each
step, avoiding repeated full-table uploads.


\subsection{Capacity-Aware Scheduling}
\label{sec:capacity-scheduling}

\begin{figure}[t]
    \centering
    \includegraphics[width=\linewidth]
    {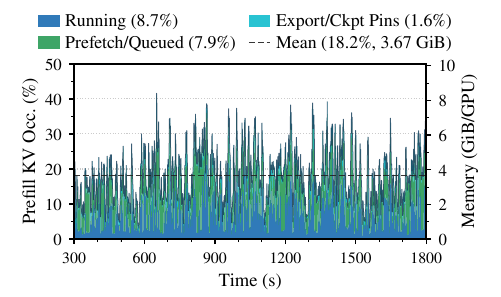}
    \caption{\textbf{Bursty local prefill KV occupancy over time.}
    }
    \vspace{-0.5cm}
    \label{fig:prefill_occupancy}
\end{figure}

On paired prefill instances ($P$), persistent decode cold KV shares
HBM with highly bursty local prefill demand, decoupling HBM occupancy
from prefill compute load.
As shown in Figure~\ref{fig:prefill_occupancy}, although local prefill
occupancy averages only 18.2\%, transient bursts from running requests
and prefetched/queued prefixes repeatedly spike past 40\% ($>2\times$
the mean).
Because HBM occupancy is no longer reflected by compute load,
scheduling requests solely based on compute load (e.g., queue depth)
can dispatch these bursts onto $P$ instances already heavily occupied
by decode cold KV, oversubscribing physical memory and causing hard
admission stalls.
Our capacity-aware scheduler prevents oversubscription while preserving
cluster-wide prefill compute balance.

\noindent\textbf{Symmetric deployments ($N_P = N_D$): co-balancing
compute and KV.}
When every prefill instance is paired with a decode instance, all $P$
instances carry decode cold KV, but their occupancies diverge
dynamically as sessions arrive and finish.
Rather than routing solely by queue depth, the scheduler tracks each
instance's \emph{effective} KV occupancy, combining live engine memory
telemetry with in-flight commitments.
Incoming prompts are steered away from high-occupancy $P$ instances
toward those with ample effective headroom, simultaneously balancing
prefill compute and both transient and retained KV across pairs.

\noindent\textbf{Asymmetric deployments ($N_P > N_D$): balancing
compute while maximally skewing prefill KV.}
When standalone prefill instances ($P_{\mathrm{std}}$) carry no decode
cold KV, baseline memory pressure is inherently asymmetric.
A straightforward approach that balances KV evenly across all instances
leaves $P$ vulnerable to oversubscription, whereas unconditionally
offloading all high-reuse requests to $P_{\mathrm{std}}$ destroys
compute balance and saturates $P_{\mathrm{std}}$'s queues.
The key insight is that prefill requests exhibit severe
compute--memory asymmetry: cold prompts have large new-token tails $T$
and dominate prefill FLOPs while pinning little pre-loaded prefix KV,
whereas long-prefix multi-turn requests (large prefix $\ell$, short
tail $T$) immediately load and pin massive prefix KV upon admission
while consuming only a small share of cluster compute.
Our scheduler exploits this asymmetry to preserve compute balance
while \emph{deliberately skewing transient prefill KV away from $P$
and onto $P_{\mathrm{std}}$}.
When $P$ has ample headroom, requests execute directly on $P$ to
utilize its compute and avoid cross-node cold-KV import overhead; once
$P$'s effective occupancy crosses a safety threshold or $P$ becomes
busy, the scheduler spills high-reuse ($\ell/T$) requests to
$P_{\mathrm{std}}$, eliminating most of $P$'s transient KV spikes
with minimal compute imbalance, and dynamically lands their resulting
cold KV on the most lightly loaded $P$ with sufficient headroom once
prefill completes.


\begin{figure}[t]
    \centering
    \includegraphics[width=\columnwidth]
    {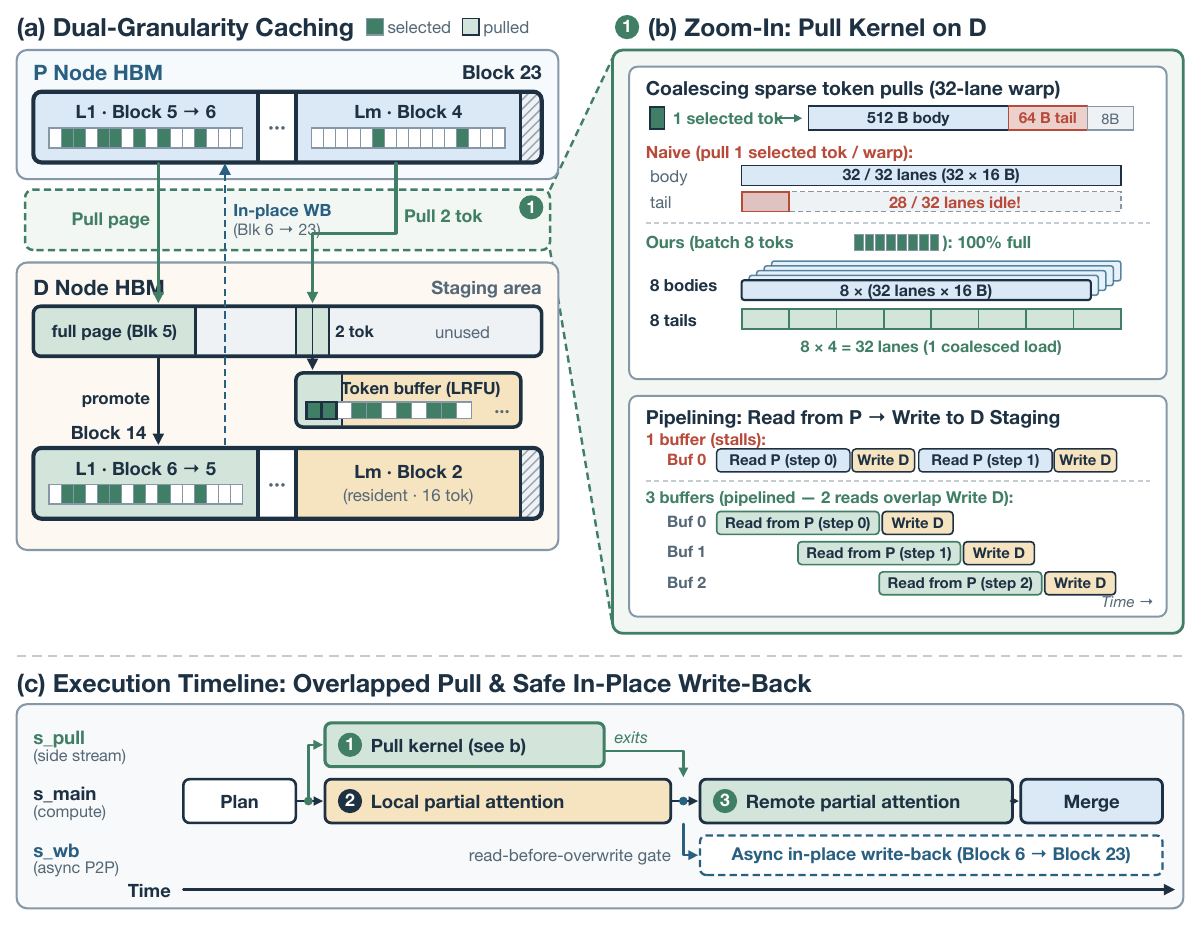}
    \caption{\textbf{Dual-granularity caching and overlapped
retrieval.}
(a) $D$ promotes hot pages and buffers selected rows
from cold pages.
(b) A pull kernel on $D$ retrieves KV
from $P$ over NVLink via coalesced, pipelined
transfers.
(c) Local attention overlaps retrieval before merging
with remote attention results. Writeback respects
outstanding reads.}
    \label{fig:decode_pull_combined}
\end{figure}

\subsection{Dual-Granularity Caching and Retrieval}
\label{sec:cache-retrieval}

Retaining cold pages on $P$ expands decode KV capacity,
but selected KV entries missing from $D$ must be retrieved
over NVLink before attention can complete.
Doing so exposes a granularity dilemma: serving
engines such as vLLM manage KV caches via page tables at
coarse block granularity (typically 16--256 tokens per
block), whereas native sparse attention selects individual
tokens dynamically at every decode step.

\subsubsection{Page and Token Caching}

\textbf{Single-granularity caching fails at either extreme.}
If hot and cold KV movement between $P$ and $D$ is managed
purely at block granularity using conventional LRU, selecting
even a few tokens inside a cold block triggers a full-block
fetch and a full-block writeback of the evicted block,
wasting substantial interconnect bandwidth and polluting
decode HBM with unaccessed tokens.
Conversely, tracking and migrating the entire KV cache at
token granularity would turn the per-layer page table into
a token table, inflating metadata size and update overhead
by $16\times$--$256\times$, which is prohibitive under
tight decode step budgets.

\textbf{Heat-gated block promotion and token-granular fetching balance bandwidth and metadata.}
To avoid both extremes, UnifiedSparse adopts dual-granularity KV
management (Figure~\ref{fig:decode_pull_combined}(a)),
keeping main KV storage and per-layer page tables at block
granularity while fetching and caching remaining sparse
misses at token granularity.
At the block level, rather than using aggressive LRU,
UnifiedSparse tracks each page's exponentially decayed access
heat.
For each request and sparse layer, UnifiedSparse counts the
selected entries $c_t(p)$ in page $p$ at step $t$ and
updates its heat:
\begin{equation}
    h_t(p) = \alpha h_{t-1}(p) + c_t(p).
    \label{eq:page-heat}
\end{equation}
A cold page $p_{\mathrm{in}}$ is promoted to replace a
resident page $p_{\mathrm{out}}$ (via an in-place swap)
only when
\begin{equation}
    h_t(p_{\mathrm{in}})
    \ge r\,h_t(p_{\mathrm{out}}),
    \label{eq:page-promotion}
\end{equation}
subject to a per-request, per-layer, per-step cap of four
swaps (with $\alpha=0.7$ and $r=1.5$).
This criterion promotes only pages with sustained multi-token
access demand, bounding full-page fetches and writebacks.
For all remaining missed tokens in cold pages that do not
qualify for whole-page promotion, UnifiedSparse fetches only the
missing KV entries at token granularity, avoiding full-block
transfer amplification.

\textbf{A bounded token buffer prevents repeated remote re-fetches.}
Rather than discarding these token-granular fetched entries
immediately after attention (which would repeatedly re-fetch
frequently selected cold-page tokens in subsequent steps), $D$
caches them in a small, bounded per-request, per-layer token
buffer (e.g., 1K entries).
After sparse selection, $D$ checks its local page cache
first and then the token buffer, fetching only entries
absent from both (Figure~\ref{fig:decode_pull_combined}(a)).

\subsubsection{Overlapped NVLink Retrieval}

\textbf{Split partial attention overlaps NVLink retrieval with local compute.}
To hide remote KV fetch latency on the decode critical path,
UnifiedSparse overlaps NVLink retrieval with local attention
execution (Figure~\ref{fig:decode_pull_combined}(c)).
After sparse selection, $D$ partitions the selected entries
into local hits and remote misses, launching local partial
attention on the main compute stream while concurrently
fetching misses from $P$ on a side stream.
Once retrieval completes, $D$ computes attention over the
fetched entries and merges the two partial outputs using
their softmax normalization
statistics~\cite{flashattention2022,flashinfer2025}.
The resulting attention critical path is approximately
\begin{equation}
    T_{\mathrm{attn}} \approx
    T_{\mathrm{sel}}
    + \max(T_{\mathrm{loc}}, T_{\mathrm{ret}})
    + T_{\mathrm{rem}}
    + T_{\mathrm{merge}},
    \label{eq:retrieval-overlap}
\end{equation}
where $T_{\mathrm{sel}}$, $T_{\mathrm{loc}}$,
$T_{\mathrm{ret}}$, $T_{\mathrm{rem}}$, and
$T_{\mathrm{merge}}$ denote sparse selection, local
attention, remote retrieval, remote attention, and merge
latency, respectively.
Thus, our design goal is to keep remote retrieval latency
$T_{\mathrm{ret}}$ within the local attention window
$T_{\mathrm{loc}}$ without interfering with ongoing prefill
execution on $P$.

\textbf{Decode-side pulling and hardware multicast eliminate prefill contention and egress bottlenecks.}
Because prefill is compute-bound whereas decode attention is
memory-bandwidth-bound, UnifiedSparse runs a lightweight pull
kernel on a side stream of $D$ rather than on $P$, avoiding
SM contention with prefill while negligibly affecting $D$'s
local attention.
However, under TP decoding for MLA models, every participating
TP rank requires the exact same missed latent KV entries;
naive per-rank unicast transfers from $P$ bottleneck
aggregate delivery at a single prefill GPU's NVLink egress
bandwidth (e.g., 450\,GB/s on H20), effectively dividing
available bandwidth by the TP degree.
UnifiedSparse eliminates this bottleneck via NVLink Switch
hardware multicast: each shared miss is read once from $P$
and replicated in hardware across all participating TP ranks,
scaling aggregate delivered bandwidth up to the TP degree
times a single GPU's NVLink bandwidth (e.g.,
$450 \times \mathrm{TP}$\,GB/s on H20).

\textbf{Coalescing and multi-buffer pipelining saturate NVLink on scattered token reads.}
In addition, dual-granularity caching turns contiguous block
transfers into scattered, token-granular remote reads,
where naive per-token pulls suffer from underutilized warp
lanes on unaligned tails and pipeline stalls from NVLink
remote-read round-trip latency.
As illustrated in Figure~\ref{fig:decode_pull_combined}(b),
UnifiedSparse's pull kernel batches multiple sparse tokens per
warp for full-warp coalescing and employs multi-buffer
software pipelining to keep enough remote load instructions
in flight to saturate NVLink bandwidth, keeping
$T_{\mathrm{ret}}$ hidden behind $T_{\mathrm{loc}}$.

\section{Implementation}
\label{sec:implementation}

UnifiedSparse is implemented as a distributed, PD-disaggregated LLM serving
system based on vLLM~v0.25.0~\cite{pagedattention2023}.
We implement its per-layer KV pool manager, capacity-aware request
scheduler, dual-granularity cache controller, and custom NVLink
retrieval kernels in over 55,000 lines of Python and CUDA/C++ code
($\sim$37K lines of Python and $\sim$18.5K lines of CUDA/C++).

\begin{figure*}[t]
  \centering
  \includegraphics[width=0.9\textwidth]{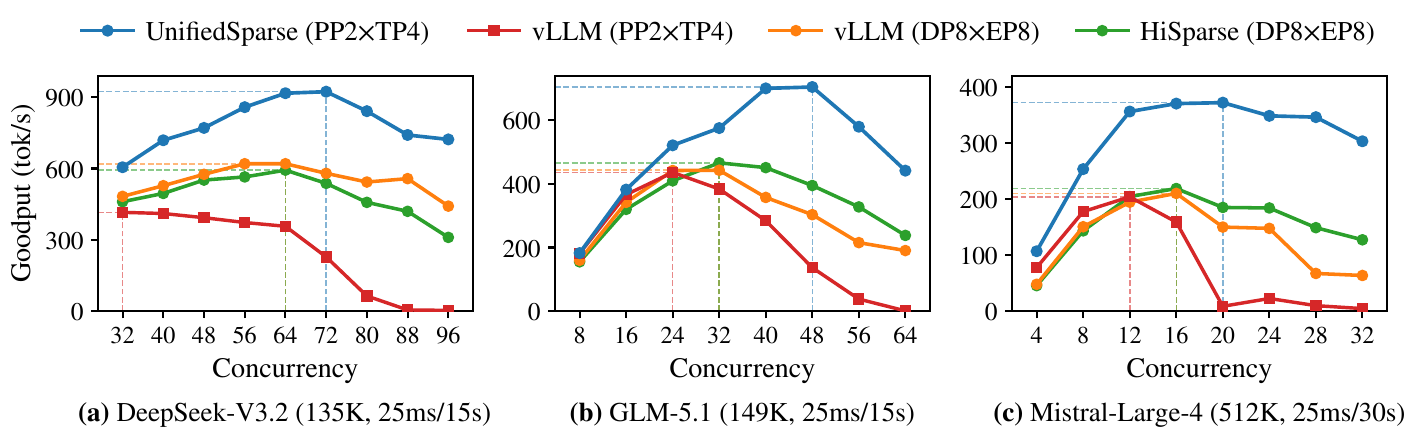}
  \caption{\textbf{End-to-end goodput across three
sparse-attention LLMs on 32 H20-3e GPUs (2P2D).}
Dashed lines mark peak goodput and corresponding
concurrency.
UnifiedSparse achieves $1.49\times$--$1.77\times$ the
peak goodput of vLLM-DP8, $1.51\times$--$1.70\times$
that of HiSparse, and $1.62\times$--$2.22\times$
that of non-pooled vLLM-TP4.}
  \label{fig:goodput-3models}
\end{figure*}

\section{Evaluation}
\label{sec:evaluation}

We evaluate UnifiedSparse across three production-scale sparse-attention
LLMs and long-context multi-turn agentic workloads. Our evaluation
answers four questions: (1)~\emph{end-to-end goodput}: how much SLO-constrained
goodput UnifiedSparse achieves over HBM-only and host-offloading baselines
across model depths and context lengths (\S\ref{sec:eval-e2e}),
(2)~\emph{SLO sensitivity}: how UnifiedSparse's advantage behaves as latency targets tighten or
relax (\S\ref{sec:eval-slo}), (3)~\emph{performance breakdown}: how cross-phase pooling,
dual-granularity caching, and NVLink retrieval contribute to
gains (\S\ref{sec:eval-breakdown}), and (4)~\emph{asymmetric deployments}: how capacity-aware scheduling
prevents HBM oversubscription and improves SLO goodput in
asymmetric deployments (\S\ref{sec:eval-kv-balanced}).

\subsection{Experimental Setup}
\label{sec:eval-setup}

\noindent\textbf{Testbed.}
We evaluate on a four-node cluster with 32 NVIDIA H20-3e GPUs
(141\,GiB HBM3e each) in a 2P2D disaggregated deployment (16 prefill
and 16 decode GPUs). Each node houses eight NVLink-connected GPUs,
2.2\,TiB host DRAM, and eight RoCE RDMA NICs.

\noindent\textbf{Models.}
We evaluate three MLA+DSA MoE models with FP8 KV caches spanning
increasing memory pressure: DeepSeek-V3.2~\cite{deepseekv32_2025}
(671B/37B active, FP8, MTP $k{=}1$), GLM-5.1~\cite{zeng2026glm}
(744B/40B active, FP8, MTP $k{=}1$), and
Mistral-Large-4~\cite{mistralai2026mistrallarge4} (1T/52B active,
NVFP4, DSpark $k{=}3$).

\noindent\textbf{Workloads.}
We replay anonymized production Claude Code traces from AgentX
(SemiAnalysis InferenceX~v3)~\cite{agentx_2026} (up to 1M tokens,
$>94\%$ prefix reuse) in a closed-loop multi-turn AIPerf harness,
running 30 minutes at each fixed concurrency. Production clusters
route short and long contexts to separate pools; to isolate the
memory-bound long-context pool targeted by UnifiedSparse and HiSparse, we
filter out short requests and sub-agent calls and clip turns to each
model's context window. The resulting subsets average 135K/1.2K,
149K/1.2K, and 512K/2.3K input/output tokens for DeepSeek-V3.2,
GLM-5.1, and Mistral-Large-4, respectively.

\noindent\textbf{Metrics and SLOs.}
Our primary metric is \emph{SLO-constrained goodput}: aggregate output
throughput (tok/s) from requests meeting both TTFT and ITL SLOs.
Following SemiAnalysis InferenceX~v2~\cite{inferencex_v2_2026}
(35--50\,tok/s/user for interactive coding), we set the default ITL
SLO to 25\,ms (40\,tok/s/user), and the TTFT SLO to 15\,s for
DeepSeek-V3.2 and GLM-5.1 and 30\,s for Mistral-Large-4 (whose prompts
are over $3\times$ longer).

\noindent\textbf{Baselines.}
All systems run on vLLM~v0.25.0~\cite{pagedattention2023} and share a
2.4\,TB (600\,GB/node) RDMA MooncakeStore~\cite{mooncake2025} prefix
cache. Under the same 32-GPU 2P2D budget, UnifiedSparse keeps
12\% hot KV pages on decode HBM and pools 88\% on NVLink-paired
prefill HBM (\S\ref{sec:eval-breakdown}). We compare against three
baselines spanning the three alternative designs: topology-only,
pure-HBM parallelism, and host-memory offloading.
\begin{itemize}
  \item \textbf{vLLM-TP4} ($\text{PP2}\times\text{TP4}$ in figures):
  Matches UnifiedSparse's topology (two 2-node pairs of
  $\text{PP2}\times\text{DP4}$ prefill and
  $\text{PP2}\times\text{TP4}$ decode) without KV pooling, isolating
  the pooling gain.
  \item \textbf{vLLM-DP8} ($\text{DP8}\times\text{EP8}$ in figures):
  Mainstream pure-HBM MLA baseline running
  $\text{DP8}\times\text{EP8}$ on both prefill and decode nodes to
  avoid TP KV replication.
  \item \textbf{HiSparse}~\cite{hisparse2026}: Extends vLLM-DP8 with a
  64\,GiB/rank (512\,GiB/node) PCIe host-DRAM sparse KV pool.
\end{itemize}

\begin{figure*}[t]
  \centering
  \includegraphics[width=0.9\textwidth]{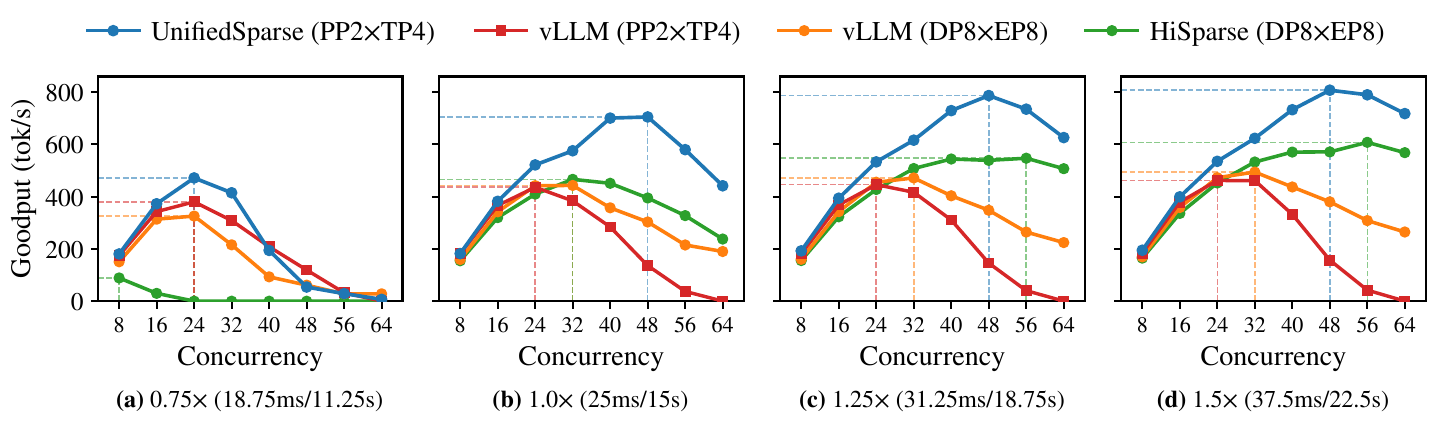}
  \caption{\textbf{Sensitivity to latency SLOs on
GLM-5.1 (149K).}
ITL and TTFT targets scale from $0.75\times$ to
$1.5\times$ of the basic SLO (25\,ms/15\,s).
UnifiedSparse achieves $1.24\times$--$1.51\times$ the
peak goodput of the strongest baseline at each scale.}
  \label{fig:slo-scale-glm51}
\end{figure*}
\vspace{-0.5cm}
\subsection{End-to-End Performance}
\label{sec:eval-e2e}

UnifiedSparse improves peak SLO-constrained goodput by
$1.49\times$--$1.77\times$ over vLLM-DP8, $1.51\times$--$1.70\times$
over HiSparse, and $1.62\times$--$2.22\times$ over unpooled vLLM-TP4
across all three models (Figure~\ref{fig:goodput-3models}). Under
overload on DeepSeek-V3.2 and Mistral-Large-4, its goodput at maximum
concurrency still exceeds every baseline's peak.

Two bottlenecks explain both the baseline ranking across models and
UnifiedSparse's gains.
First, HBM capacity wall (vLLM-TP4, vLLM-DP8): replicating MLA
latent KV across TP4 ranks exhausts decode HBM earliest on every
model, pushing vLLM-TP4's P90 TTFT past $1{,}600$\,s and collapsing
goodput near zero. vLLM-DP8 removes replication; on DeepSeek-V3.2
(135K, smallest weights), it saturates compute before HBM and beats
HiSparse. Once larger weights or longer contexts shrink HBM headroom
on GLM-5.1 (149K) and Mistral-Large-4 (512K), isolated per-rank HBM
still saturates, inflating P90 TTFT to 90--115\,s.
Second, PCIe latency wall (HiSparse): host-DRAM offloading
relieves capacity on GLM-5.1 and Mistral-Large-4 (allowing HiSparse to
overtake vLLM-DP8), but recurring PCIe miss fetches and cross-rank
stragglers push decode ITL past the 25\,ms SLO. On DeepSeek-V3.2,
where DP8 is not memory-bound, this PCIe tax lowers peak goodput
below vLLM-DP8.

Pooling 88\% of cold KV in NVLink-paired prefill HBM avoids both
bottlenecks, eliminating decode queueing while keeping TP4's low step
latency. UnifiedSparse's peak goodput gains therefore grow with memory
pressure: $1.49\times$ over vLLM-DP8 on DeepSeek-V3.2, $1.59\times$
over vLLM-DP8 and $1.51\times$ over HiSparse on GLM-5.1, and
$1.77\times$ and $1.70\times$ on Mistral-Large-4, respectively.

\begin{figure*}[t]
  \centering
  \includegraphics[width=0.9\textwidth]{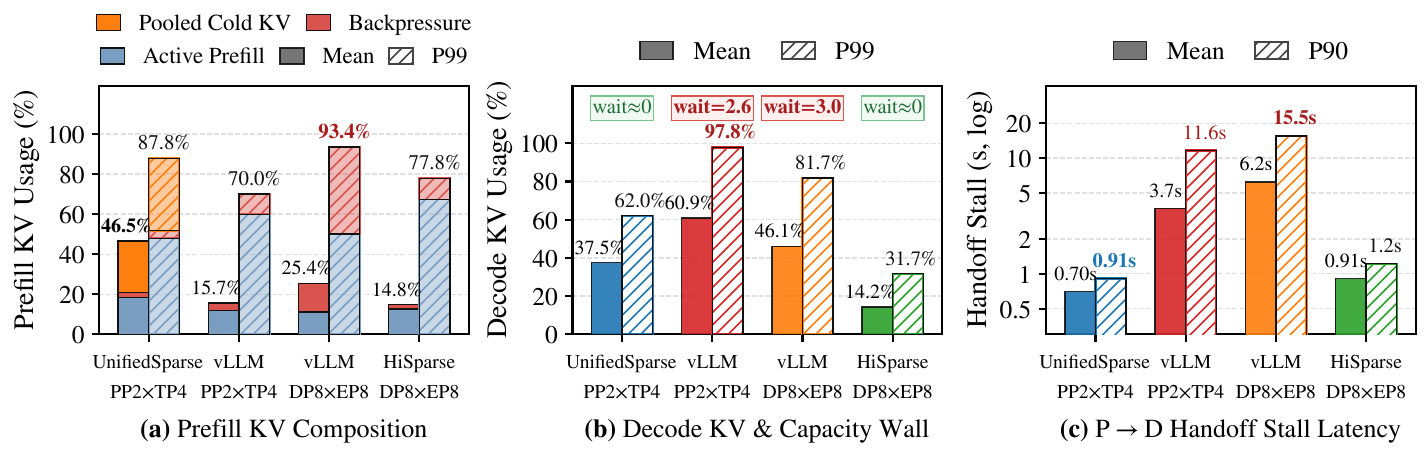}
  \caption{\textbf{Capacity relief and backpressure reduction
on GLM-5.1 (149K, concurrency 40).}
(a) Prefill KV composition.
(b) Decode KV occupancy and admission waiting.
(c) Prefill-to-decode handoff stalls.
UnifiedSparse reduces decode memory pressure and handoff
latency by repurposing prefill HBM.
P99 is computed across per-rank samples;
HiSparse reports GPU HBM occupancy.}
  \label{fig:kv-backpressure}
\end{figure*}

\begin{figure}[t]
  \centering
  \includegraphics[width=\linewidth]{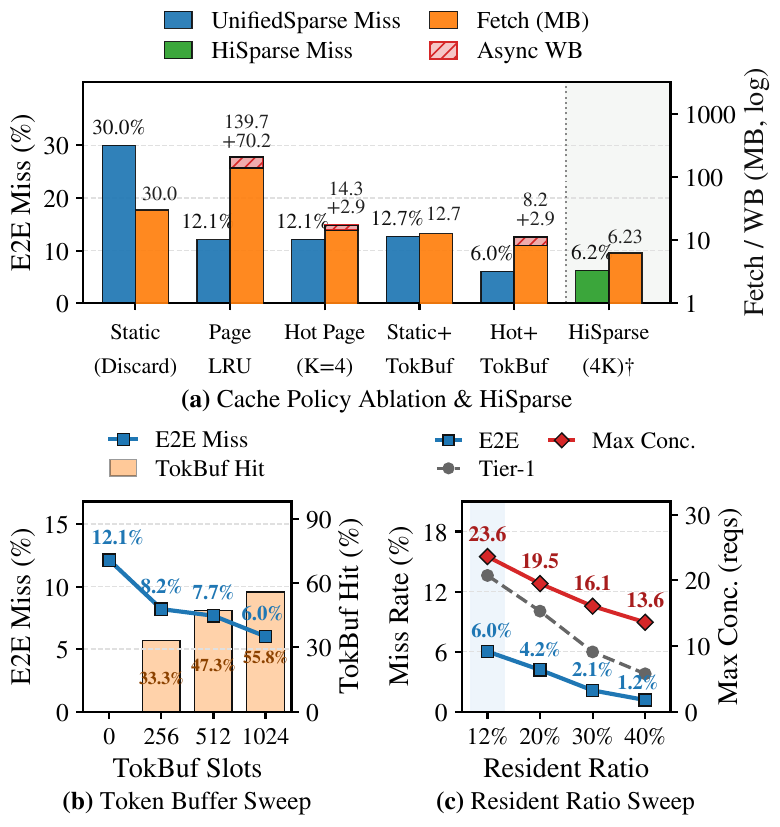}
  \caption{\textbf{Dual-granularity cache ablation on
GLM-5.1 (149K, 78 layers).}
(a) Miss rate, per-request fetch traffic, and writeback
traffic across cache policies.
(b) Effect of token-buffer capacity.
(c) Trade-off between miss rate and decode concurrency
as the resident hot-page ratio increases.}
  \label{fig:cache-ablation}
\end{figure}

\subsection{Sensitivity to SLO Constraints}
\label{sec:eval-slo}

We scale both ITL and TTFT targets on GLM-5.1 (149K) from $0.75\times$
to $1.5\times$ of the default SLO (Figure~\ref{fig:slo-scale-glm51}).
UnifiedSparse achieves $1.24\times$--$1.51\times$ the peak goodput of the
strongest baseline at every scale.

\noindent\textbf{Strict SLOs ($0.75\times$: 18.75\,ms / 11.25\,s).}
Per-step decode latency becomes the binding limit
(Figure~\ref{fig:slo-scale-glm51}(a)). HiSparse's PCIe retrieval
overhead breaches the tighter ITL target at low load, dropping goodput
near zero by concurrency 24. Lower step latency lets even unpooled
vLLM-TP4 beat vLLM-DP8, while UnifiedSparse combines TP4 latency with
pooled capacity to reach $1.24\times$, $1.45\times$, and $5.30\times$
the peak goodput of vLLM-TP4, vLLM-DP8, and HiSparse, respectively.

\noindent\textbf{Relaxed SLOs ($1.25\times$ and $1.5\times$).}
The two baseline classes diverge
(Figure~\ref{fig:slo-scale-glm51}(c)--(d)). HBM-only baselines gain
only 6\%--12\% from $1.0\times$ to $1.5\times$: once decode HBM
saturates, queueing causes hundred-second TTFT spikes that moderate
SLO slack cannot absorb. HiSparse recovers as looser ITL hides PCIe
transfers, yet UnifiedSparse still beats HiSparse by
$1.33\times$--$1.44\times$ and both vLLM baselines by
$1.63\times$--$1.76\times$.

\subsection{Effectiveness Breakdown and Ablations}
\label{sec:eval-breakdown}

We dissect UnifiedSparse's gains on GLM-5.1 (149K) along three dimensions:
cross-phase capacity relief, dual-granularity caching, and NVLink
retrieval efficiency.

\noindent\textbf{Capacity relief and backpressure elimination.}
Figure~\ref{fig:kv-backpressure} shows how cross-phase pooling
relieves decode contention without raising peak prefill memory usage
(confirming Figure~\ref{fig:kv-composition}). In vLLM-DP8 at
concurrency 40, saturated decode ranks (81.7\% P99,
\texttt{wait}=3.0) stall P$\to$D handoff and pin completed prompts in
prefill HBM: \emph{Backpressure} occupies 14.3\% of prefill HBM on
average (56\% of used KV) and 43.4\% of prefill HBM at P99. Lending
prefill HBM as \emph{Pooled Cold KV} (25.6\% mean, 36.2\% P99) lowers
decode P99 occupancy to 62.0\% with near-zero waiting and cuts P90
handoff stalls by $17.0\times$ (to 0.91\,s). Because backpressure
disappears, UnifiedSparse's P99 prefill HBM usage (87.8\%) stays lower
than vLLM-DP8's (93.4\%), converting stalled prefill memory into
active decode capacity.

\noindent\textbf{Dual-granularity caching and hot-page ratio.}
Figure~\ref{fig:cache-ablation} shows that dual-granularity caching
cuts miss traffic while a 12\% hot-page ratio maximizes decode
concurrency. Over static placement plus a 1,024-slot token buffer,
adding bounded hot-page promotion ($K{=}4$) halves end-to-end misses
to 6.0\% (matching HiSparse's 4K-slot buffer) and cuts critical-path
fetch traffic by 35.3\%, adding only 2.9\,MB/step of off-critical-path
writeback (Figure~\ref{fig:cache-ablation}(a)). Increasing
token-buffer slots from 0 to 1,024 lowers misses from 12.1\% to 6.0\%
by absorbing cold-page reuse without full-page transfers
(Figure~\ref{fig:cache-ablation}(b)). Raising hot-page residency from
12\% to 40\% further lowers misses (6.0\% to 1.2\%) but reduces
maximum decode concurrency from 23.6 to 13.6 requests
(Figure~\ref{fig:cache-ablation}(c)). Operating at 12\% maximizes
batch capacity while keeping remaining misses small enough to hide
over NVLink.
\vspace{-0.2cm}
\begin{figure}[t]
  \centering
  \includegraphics[width=\linewidth]{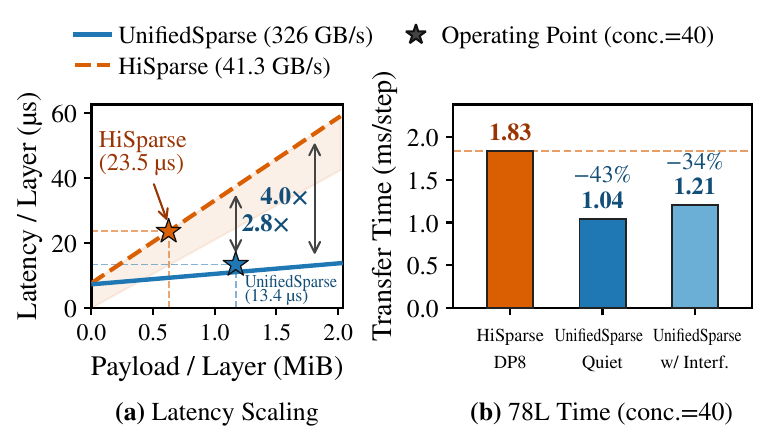}
  \caption{\textbf{NVLink retrieval efficiency and prefill
interference on GLM-5.1 (149K, MTP $k=1$).}
(a) Per-layer transfer latency versus per-GPU payload.
Stars mark operating points at concurrency 40.
(b) Across 78 layers, UnifiedSparse reduces transfer latency
by 43\% without prefill interference and 34\% under
concurrent prefill, relative to HiSparse.}
  \label{fig:ukv-vs-hisparse-transfer}
\end{figure}

\noindent\textbf{NVLink Switch retrieval and prefill interference.}
Figure~\ref{fig:ukv-vs-hisparse-transfer} compares UnifiedSparse's
persistent NVLink Switch multicast against HiSparse's PCIe transfers,
showing 43\% lower 78-layer transfer time when prefill is quiet and
34\% lower under concurrent prefill. Under TP4, all four decode ranks
need the same missed MLA KV, which would quadruple source traffic
under unicast. Hardware multicast over NVLink Switch removes this
amplification and delivers 326\,GB/s marginal bandwidth versus
41.3\,GB/s over PCIe (Figure~\ref{fig:ukv-vs-hisparse-transfer}(a)).
At concurrency 40, despite a larger per-GPU payload than DP8,
UnifiedSparse reduces 78-layer transfer latency from 1.83\,ms to 1.04\,ms
when prefill is quiet and 1.21\,ms under active prefill kernels
(Figure~\ref{fig:ukv-vs-hisparse-transfer}(b)). This lets UnifiedSparse
keep TP4 decoding and its lower dense-layer compute and
synchronization latency over HiSparse.

\begin{figure}[t]
  \centering
  \includegraphics[width=\linewidth]{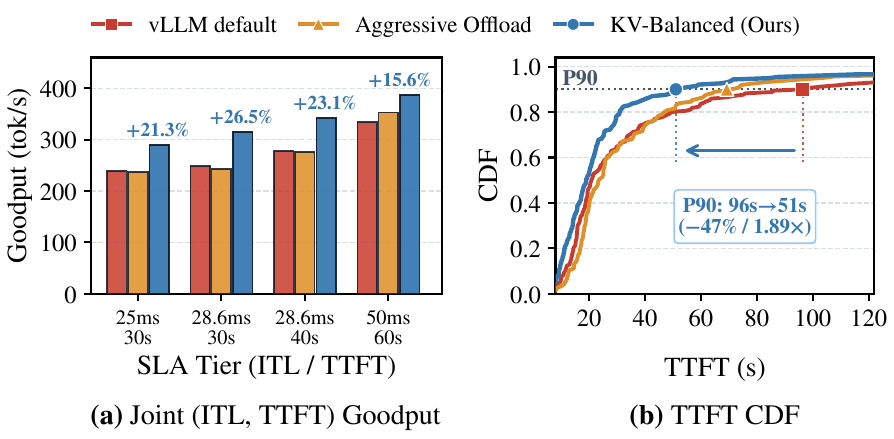}
  \caption{\textbf{Capacity-aware scheduling on
Mistral-Large-4 (512K, 40-GPU 3P2D, concurrency 32).}
(a) KV-Balanced improves SLO-constrained goodput
by 15.6\%--26.5\% over default routing.
(b) It reduces P90 TTFT from 96\,s to 51\,s.}
  \label{fig:kv-balanced-goodput}
\end{figure}

\begin{figure}[t]
  \centering
  \includegraphics[width=\linewidth]{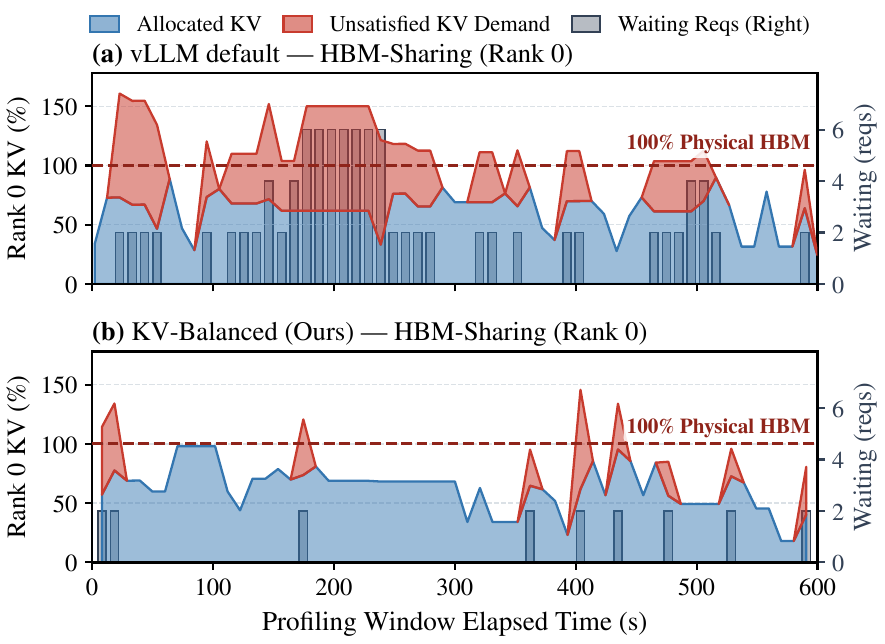}
  \caption{\textbf{KV demand and queue depth on a representative
HBM-sharing prefill rank (Mistral-Large-4, 512K,
40-GPU 3P2D, concurrency 32).}
Compared with default routing, KV-Balanced reduces
oversubscription and admission stalls.
Unsatisfied KV demand represents queued requests'
KV requirements for one chunked-prefill step
($B=2048$).}
  \label{fig:kv-balanced-rank0}
\end{figure}

\subsection{Scheduling in Asymmetric Deployments}
\label{sec:eval-kv-balanced}

We evaluate our capacity-aware scheduler (\S\ref{sec:capacity-scheduling}) on an asymmetric 40-GPU 3P2D
deployment running Mistral-Large-4 (512K context, concurrency~32):
two NVLink-paired HBM-sharing groups (8~prefill DP ranks paired with
2~TP4 decode instances, 32~GPUs) and one standalone prefill instance
(4~DP ranks, 8~GPUs) sharing the RDMA prefix cache. Running all
policies on the identical serving engine, we compare:
(1)~\textbf{vLLM Default}, vLLM's standard least-loaded, session-sticky
routing across all 12 prefill ranks without live KV-headroom gating;
(2)~\textbf{Aggressive Offload}, which unconditionally diverts
high-reuse turns to the standalone instance (sending 86.6\% of
requests to one-third of the prefill GPUs); and
(3)~\textbf{KV-Balanced}, our capacity-aware scheduler, which executes
prompts directly on HBM-sharing ranks when live headroom permits,
spills high-reuse ($\ell/T$) prompts to standalone ranks under memory
pressure to preserve compute balance while skewing prefill KV away
from sharing ranks, and dynamically lands their cold KV once prefill
finishes.

\noindent\textbf{SLO goodput and tail-latency gains.}
Figure~\ref{fig:kv-balanced-goodput} shows that KV-Balanced improves
joint (ITL, TTFT) goodput by 15.6\%--26.5\% over vLLM Default across
all four SLO tiers (Figure~\ref{fig:kv-balanced-goodput}(a)). This
gain comes from shortening the TTFT tail: KV-Balanced cuts P90 TTFT by
47\% (96\,s to 51\,s, Figure~\ref{fig:kv-balanced-goodput}(b)) while
raising decode concurrency from 12.3 to 13.4 requests with zero
preemptions. In contrast, Aggressive Offload lowers steady throughput
by 5.1\% and degrades tight-tier goodput below vLLM Default by
0.6\%--2.3\%. Because cold KV must still return to HBM-sharing pools,
sending 86.6\% of requests to one-third of prefill GPUs only moves
queueing to the standalone tier, leaving cluster-wide waiting nearly
unchanged (10.4 vs.\ 10.5 requests).

\noindent\textbf{Root cause: eliminating HBM oversubscription without
queue shifting.}
Figure~\ref{fig:kv-balanced-rank0} explains this gap on a
representative HBM-sharing rank, showing that headroom gating removes
oversubscription without shifting queues. Both policies sustain about
62\% productive KV occupancy cluster-wide, but vLLM Default repeatedly
dispatches long prompts onto sharing ranks holding decode cold KV,
oversubscribing physical HBM for 35.4\% of the window and stalling
admission for 26.3\% across the eight sharing ranks. Gating dispatch
on live headroom cuts cluster-wide oversubscription by $3.3\times$ and
hard stalls by 61\%. Unlike Aggressive Offload, sharing ranks still
handle comparable direct long-context load while total waiting across
all cluster queues drops by 34\%.

\section{Related Work}
\label{sec:related-work}

\subsection{KV Cache Placement and Retrieval}

Prior work reduces GPU memory demand through KV offloading
and selective retention.
FlexGen distributes inference tensors across GPU memory,
host memory, and disk~\cite{flexgen2023}.
H2O, SnapKV, and StreamingLLM reduce the retained KV
footprint through selective token
retention~\cite{h2o2023,snapkv2024,streamingllm2024}.
Quest, ShadowKV, and InfiniGen exploit query-dependent
selection, compressed representations, and access
prediction to reduce KV accesses or
transfers~\cite{quest2024,shadowkv2025,infinigen2024}.
Unlike these eviction and approximation methods, native sparse
attention requires exact access to the full KV history.

For native sparse attention, HiSparse maintains complete
KV histories in host memory and resolves selected
entries through hierarchical caching~\cite{hisparse2026}.
LeanSparse reduces prefill and decode memory requirements
through layer-wise streaming and coarse-to-fine
indexing~\cite{leansparse2026}.
KVDrive coordinates caching, pipeline scheduling, and
data movement across GPU memory, host DRAM, and
SSDs~\cite{kvdrive2026}.
OasisKV extends decode KV capacity under PD disaggregation
by retaining prompt KV in prefill-side host memory and
prefetching blocks using speculative-decoding
lookahead~\cite{oasiskv2026}.
In contrast, UnifiedSparse retains cold KV in prefill HBM
and serves misses over NVLink, combining dual-granularity
caching with overlapped retrieval and attention within
a layer.

CachedAttention and LMCache manage reusable KV across
requests and memory tiers~\cite{cachedattention2024,lmcache2025}.
Strata accelerates cached-context loading through
GPU-assisted I/O and cache-aware scheduling~\cite{strata2026},
while Janus optimizes sparse KV retrieval from SSDs
during append prefill~\cite{janus2026}.
These efforts optimize KV reuse and context
loading, complementing UnifiedSparse's focus on recurring
decode-time KV retrieval.

\subsection{KV Allocation and Memory Sharing}

PagedAttention enables incremental KV allocation and sharing
through noncontiguous physical blocks~\cite{pagedattention2023},
while vAttention uses virtual memory management to preserve
contiguous virtual KV addresses~\cite{vattention2025}, but both
reclaim physical blocks across all layers together.
semi-PD achieves disaggregated computation and unified
storage through SM-level resource partitioning within
GPUs~\cite{semipd2025}.
However, co-locating both phases on the same GPU induces
severe HBM bandwidth contention (which SM partitioning cannot
isolate), degrading decode latency and coupling prefill and
decode parallelism.
Unlike semi-PD, UnifiedSparse isolates prefill and decode
computation on separate GPUs while pooling their HBM over
NVLink, avoiding intra-GPU bandwidth interference and
preserving independent phase scaling.

\subsection{Capacity-Aware Scheduling}

DistServe and Splitwise enable phase-specific resource
allocation through PD
disaggregation~\cite{distserve2024,splitwise2024}.
Orca and Sarathi-Serve improve execution scheduling
through iteration-level batching and chunked
prefills~\cite{orca2022,sarathi2024}, while Llumnix balances
load through live request migration~\cite{llumnix2024}.
SGLang, MemServe, Preble, and Mooncake incorporate
KV locality into request scheduling and
placement~\cite{sglang2024,memserve2024,preble2025,mooncake2025}.
DualPath balances storage traffic across prefill and
decode engines through dual-path KV loading~\cite{dualpath2026}.


\section{Conclusion}

We present UnifiedSparse, a cross-phase KV management system
that decouples KV storage placement from computation
parallelism in PD-disaggregated LLM serving.
By pooling HBM across prefill and decode GPUs and serving
remote KV misses over NVLink, UnifiedSparse expands decoding
concurrency while preserving the low latency of tensor
parallelism.
Across three sparse-attention LLMs and
long-context agentic workloads, UnifiedSparse achieves
$1.49\times$--$1.77\times$ the peak SLO-constrained goodput
of vLLM-DP8 and $1.51\times$--$1.70\times$ that of HiSparse
under the same GPU budget.
More broadly, these results show that compute disaggregation
need not require memory isolation: pairing prefill and decode
within an NVLink domain turns stranded prefill HBM into usable
decode capacity.
\bibliographystyle{plain}
\bibliography{refs}

\end{document}